\documentclass[prb,reprint,notitlepage,superscriptaddress,twocolumn,floatfix]{revtex4-2}
\usepackage[pdfencoding=auto,colorlinks=true,linkcolor=blue]{hyperref}
\usepackage{amsmath}
\usepackage{graphicx}
\usepackage{lmodern}
\usepackage{bm}
\usepackage{color}
\usepackage{amssymb}
\newcommand{\be} {\begin{equation}}
\newcommand{\ee} {\end{equation}}
\renewcommand{\(}{\left(}
\renewcommand{\)}{\right)}

\DeclareMathOperator{\Ree}{Re}
\DeclareMathOperator{\Imm}{Im}
\newcommand \vol {\text{vol}}
\newcommand{\revA}[1]{#1}
\newcommand{\revB}[1]{#1}

\newcommand{\revD}[1]{#1}
\newcommand{\revE}[1]{#1}
\definecolor{RED}{rgb}{1,0,0}
\newcommand{\revF}[1]{#1}
\newcommand{\revG}[1]{#1}
\newcommand{\revH}[1]{#1}
\newcommand{\revI}[1]{#1}
\newcommand{\revJ}[1]{#1}
\newcommand{\revK}[1]{#1}
\newcommand{\revL}[1]{#1}
\newcommand{\revM}[1]{#1}
\newcommand{\revN}[1]{#1}

\newcommand{\revQ}[1]{#1}
\newcommand{\revR}[1]{#1}
\newcommand{\revS}[1]{#1}
\newcommand{\revT}[1]{#1}
\newcommand{\revU}[1]{#1}
\newcommand{\revV}[1]{#1}
\newcommand{\revW}[1]{#1}
\newcommand{\revX}[1]{#1}
\newcommand{\revY}[1]{#1}
\newcommand{\revZ}[1]{#1}
\newcommand{\revAA}[1]{#1}
\newcommand{\revAB}[1]{#1}
\newcommand{\revAC}[1]{#1}
\newcommand{\revAD}[1]{#1}
\newcommand{\revAE}[1]{#1}
\newcommand{\revAF}[1]{#1}
\newcommand{\revAG}[1]{#1}
\newcommand{\revAH}[1]{#1}
\newcommand{\revAI}[1]{#1}
\newcommand{\revAJ}[1]{#1}
\newcommand{\revAK}[1]{#1}
\newcommand{\revAL}[1]{#1}
\newcommand{\revAM}[1]{#1}
\newcommand{\revAN}[1]{#1}
\newcommand{\revAO}[1]{#1}
\newcommand{\revAP}[1]{#1}
\newcommand{\revAQ}[1]{#1}
\newcommand{\revAR}[1]{#1}
\newcommand{\revAS}[1]{#1}
\newcommand{\revAT}[1]{#1}
\newcommand{\revAU}[1]{#1}
\newcommand{\revAV}[1]{#1}

\let\oldincludegraphics\includegraphics
\renewcommand{\includegraphics}[2][]{\IfFileExists{#2}{\oldincludegraphics[#1]{#2}}{\fbox{\parbox[c][0.5\linewidth][c]{0.9\linewidth}{\centering\textcolor{red}{Placeholder: #2}}}}}
\newcommand{\nDens}{0.527}

\newcommand{\thetaZero}{0.300}

\newcommand{\tHop}{0.025}

\newcommand{\betaJ}{1200}
\newcommand{\betaWstar}{48}
\newcommand{\Llat}{60}
\newcommand{\Llatdouble}{120}
\newcommand{\Nw}{8192}
\newcommand{\Lwin}{3.22}

\newcommand{\matsRel}{1}

\newcommand{\gridZero}{5.1\times10^{-3}}
\newcommand{\cLrel}{9\times10^{-9}}
\newcommand{\cbRel}{0.5}
\newcommand{\betaJdouble}{2400}
\newcommand{\kappaFitDev}{10}

\newcommand{\contourDev}{5.4\times10^{-3}}

\newcommand{\dotBeta}{10240}
\newcommand{\dotMu}{0.02}

\newcommand{\FSDstab}{0.35}
\newcommand{\dmuFour}{-0.22}
\newcommand{\dmuFourB}{-0.23}
\newcommand{\dnStep}{0.002}
\newcommand{\DmuCheck}{0.40}
\newcommand{\gKapC}{0.5}

\newcommand{\tHopLarge}{0.0015625}
\newcommand{\LwinLarge}{8.76}
\newcommand{\betaWstarLarge}{54}
\newcommand{\betaJLarge}{3.456\times10^{5}}
\newcommand{\LlatLarge}{40}
\newcommand{\DLRwmax}{21}
\newcommand{\DLReps}{10^{-12}}

\begin{document}

\title {\revAA{Luttinger relation in charge-$4e$ superconductors at weak and strong coupling}}

\author{Yuxuan Wang}
\email{yuxuan.wang@ufl.edu}
\affiliation{Department of Physics, University of Florida, Gainesville, Florida 32611, USA}
\affiliation{\revW{Anthropic STEM Fellows Program, San Francisco, CA, USA}}

\author{Nikolay V. Gnezdilov}
\affiliation{Department of Physics, University of Florida, Gainesville, Florida 32611, USA}
\affiliation{\revD{Department of Physics and Astronomy, Dartmouth College, Hanover, New Hampshire 03755, USA}}

\begin{abstract}
  The order parameter of a charge-$4e$ superconductor enters the fermion Hamiltonian as \revE{a quartet term, which} creates or annihilates four fermions. \revA{At mean-field level, it breaks the $U(1)$ symmetry of particle number down to $\mathbb{Z}_4$ but, unlike a pair condensate, does not \revF{necessarily} gap the Fermi surface.} We ask how the volume \revE{of} a surviving Fermi surface \revH{relates} to the particle density. Luttinger's theorem equates the two when the Luttinger--Ward functional is invariant under a uniform shift of all frequencies. \revE{The quartet term \revH{breaks this invariance}, and the response to the shift gives their difference.} \revA{To leading order in the quartet term, this difference} is an imbalance between four-particle and four-hole virtual states. We evaluate it in two \revH{models}. For a weak static quartet vertex\revH{ above its pairing temperature} and a Fermi level below the band center, the Fermi surface shrinks \revH{as} the square of the order parameter. We then solve a lattice Sachdev--Ye--Kitaev model in \revE{its non-Fermi-liquid regime, which \revF{is taken to span}} a wide range of energies. There the quartet \revH{term} makes the particle-hole asymmetry of the \revE{spectrum} grow toward low energies. \revE{The asymmetry at the upper end of this range fixes the density, and that at the lower end, where the Fermi surface forms, fixes its volume.} \revX{As a result, below} half filling the Fermi surface shrinks. \revX{This flow is reminiscent of Gauss's law in a holographic AdS$_2$ bulk.}
\end{abstract}

\date{\today}

\maketitle

\section{Introduction}
Charge-$4e$ superconductors are characterized by the condensation of quartets of fermions~\cite{Ropke1998Four, Kamei2005Quartet, Wu2005Competing}. \revAU{In nuclear physics, quartets of nucleons condense as $\alpha$ particles in dilute nuclear matter~\cite{Ropke1998Four, Sogo2010Many, Guo2022Cooper} and in the Hoyle state of $^{12}$C~\cite{Tohsaki2001Alpha}, and quartets of neutrons have been proposed to coexist with pairs in neutron matter~\cite{Ma2026Evidence}.} Like a charge-$2e$ superconductor, a charge-$4e$ superconductor breaks the $U(1)$ symmetry of particle number at the mean-field level, and its most prominent distinguishing feature is the existence of fractional $h/4e$ vortices~\cite{Berg2009Charge}. Experimentally, flux periodicities of $h/4e$ and $h/6e$ have been reported in the magnetoresistance of mesoscopic rings of the kagome metal CsV$_3$Sb$_5$, in the fluctuation region above the charge-$2e$ superconducting transition~\cite{Ge2022Discovery}. \revA{Supercurrents attributed to Cooper quartets, of charge $4e$, have also been reported in Josephson junctions~\cite{Huang2022Evidence, Ciaccia2024Charge}.}

Unlike a charge-$2e$ superconductor, which forms from the Cooper instability of a Fermi surface, charge-$4e$ order can develop as a partially melted state of a multicomponent charge-$2e$ superconductor, for example from a pair-density wave when translation symmetry is restored~\cite{Berg2009Charge, Berg2009Theory}, or as a bound state of two charge-$2e$ order parameters~\cite{Fernandes2021Charge4e}. In these theories~\cite{Berg2009Charge, Berg2009Theory, Fernandes2021Charge4e, Agterberg2020Physics, Jian2021Charge, Zou2026Emergence, Radzihovsky2009Quantum, Babaev2004Superconductor, Herland2010Phase, Song2022Phase, Zhou2022Chern, Liu2023Charge, Hecker2023Cascade, Lin2025Theory, Huecker2026Vestigial} charge-$4e$ superconductivity appears at elevated temperatures, but \revA{in general} it can remain a stable phase at low temperatures or even at $T=0$~\cite{Jiang2017Charge, Wu2024dwave, Gao2026Primary, Shi2026High, Wan2026Quantum, Jin2026Direct}. \revA{Its ground-state properties have attracted much interest~\cite{Jiang2017Charge, Gnezdilov2022Solvable, Li2024Charge, Gao2025Topological, Guo2026Comparative, Guo2026Fermi}.}

At the mean-field level the charge-$4e$ order parameter enters the fermion Hamiltonian as an interaction that creates or annihilates four fermions, not as a bilinear term. Because it does not arise from a weak-coupling instability, this interaction need not be weak. In a previous work~\cite{Gnezdilov2022Solvable}, we proposed a solvable strong-coupling model of a mean-field charge-$4e$ superconductor, the SYK$_{4e}$ model, based on the Sachdev--Ye--Kitaev (SYK) model~\cite{Sachdev1993Gapless, Kitaev2015Simple, Chowdhury2022Sachdev}\revE{. We found} gapless fermionic excitations and a superfluid density reduced from the total density. \revE{A variational theory of quartet condensation of dilute fermions attributed this reduction to the gapless Fermi surface of that model~\cite{Xu2026Effective}.} \revB{In that model the quartet term, like the number-conserving SYK interaction, has random couplings, and at large $N$ the self-energy is given exactly by melon diagrams at any coupling strength. Lattice versions of the SYK model have a non-Fermi-liquid \revE{(nFL)} regime above a renormalized bandwidth and a Fermi liquid below it~\cite{Chowdhury2018Translationally}, so the Fermi surface emerges from \revE{the strongly coupled nFL regime}.}

For gapless fermionic systems, Luttinger's theorem~\cite{Luttinger1960Ground, Luttinger1960Fermi} is a nonperturbative result: the particle density equals the volume enclosed by the Fermi surface, independent of high-energy and short-distance details. Since Oshikawa's work~\cite{Oshikawa2000Topological}, the topological nature of the theorem has become clear, and it has recently been reformulated through the anomaly of the emergent loop-group symmetry of a Fermi surface~\cite{ElseSenthilPRX, Else2021Strange, Wen2021Low, Delacretaz2022Nonlinear, LaNave2025Luttinger}. In a system with unbroken $U(1)$ and translation symmetries, a violation of the theorem can then be taken as evidence of topological order~\cite{Senthil2003Fractionalized, Senthil2004Weak, Paramekanti2004Extending}. All these arguments use $U(1)$ symmetry. In a charge-$4e$ superconductor $U(1)$ is broken to $\mathbb{Z}_4$, so Luttinger's theorem need not hold.

In a charge-$2e$ superconductor with a fully gapped spectrum the question does not arise, because the bilinear order parameter gaps the Fermi surface at the mean-field level. In a charge-$4e$ superconductor the order parameter is an interaction, the residual $\mathbb{Z}_4$ symmetry forbids an anomalous propagator, and the Luttinger--Ward functional of the normal Green's function exists. As pointed out in Ref.~\cite{Gnezdilov2022Solvable}, this functional is not invariant under a uniform shift of all frequencies, and its derivative with respect to the shift is the difference between the density $n$ and the Fermi-surface volume $V_{\rm FS}$. \revB{A uniform shift $\omega\to\omega+\epsilon$ is generated by the time-dependent phase rotation $c\to e^{i\epsilon\tau}c$. A number-conserving interaction is invariant under it, which is the content of Luttinger's original argument, while a term that creates four fermions acquires the phase $e^{4i\epsilon\tau}$.} Recently, Guo~\cite{Guo2026Fermi} evaluated this difference for four fermion species with a quartet vertex of Gaussian form factor and found that its sign depends on the spatial dimension and, in two dimensions, on the momentum cutoff\revB{; \revH{that work} also solved the Dyson equation self-consistently in one dimension}.

Here we evaluate $n-V_{\rm FS}$ in two models, treating \revE{the mean-field order parameter $\Delta_{4e}$ as static}. \revB{To leading order in the quartet term, $n-V_{\rm FS}$ is an imbalance between virtual states in which the quartet term has created four particles and states in which it has created four holes, each weighted by the inverse square of its energy.} For a weak static quartet vertex in two dimensions\revB{, built from two spin-singlet pairs of small total momentum, four-particle states have more phase space than four-hole states when the band extends farther above the Fermi level than below it. The Fermi surface then shrinks, by an amount proportional to $\Delta_{4e}^2$ and to the logarithm of the ratio of these two energy ranges. Because this logarithm involves the band top, the correction is sensitive to the ultraviolet.} The result describes the state without charge-$2e$ pairing, above an exponentially small temperature at which the same vertex induces pairing.

We then turn to the lattice SYK$_{4e}$ model in \revE{the nFL regime} between the renormalized bandwidth and the interaction scale. There $n-V_{\rm FS}$ has a closed form, which counts the same imbalance with dressed propagators. In this regime the Green's function carries a particle-hole asymmetry, an imbalance of spectral weight above and below the Fermi level\revA{~\cite{Georges2001Quantum, Sachdev2015Bekenstein, Gu2020Notes}. \revX{Without the quartet coupling, the local Green's function in imaginary time is
\begin{align}
  G(\tau)&\propto\begin{cases}-\sin\big(\frac{\pi}{4}+\theta\big)\,\tau^{-1/2}, & \tau>0,\\ \;\;\,\sin\big(\frac{\pi}{4}-\theta\big)\,|\tau|^{-1/2}, & \tau<0,\end{cases}\label{eq:intro_G}\\
  n&=1-\frac{2\theta}{\pi}-\frac{\sin2\theta}{2},\label{eq:intro_conf}
\end{align}
where the angle $\theta$ measures the asymmetry and is fixed by the density $n$ (both spins) through Eq.~\eqref{eq:intro_conf}, the Georges--Parcollet--Sachdev relation~\cite{Georges2001Quantum}.} The quartet coupling makes $\theta$ grow toward low energies. Integrating this growth across the \revE{nFL} regime, we find that the Fermi-surface volume equals the density \revH{given by} Eq.~\eqref{eq:intro_conf} \revH{with} $\theta$ \revH{taken} at the low-energy end of the regime\revE{, where the Fermi liquid emerges, while the density fixes $\theta$ at the high-energy end}.} \revX{This flow is analogous to Gauss's law in a holographic AdS$_2$ bulk (Sec.~\ref{sec:flow}).} Below half filling the Fermi surface shrinks, and \revE{the \revH{predicted} Fermi-surface volume agrees} with the numerical solution of the lattice model without fitted parameters. \revX{In both models the sign follows the imbalance of spectral weight above and below the Fermi level, which is set by the position of the Fermi level in the band.} \revI{If the nFL solution stays stable as $\theta$ grows, the Fermi surface would vanish at a coupling $\Delta_c$, so the} gapless ground state of Ref.~\cite{Gnezdilov2022Solvable}, which assumed a particle-hole-symmetric \revE{nFL} solution away from half filling, \revI{exists} \revE{at most} for $\Delta_{4e}<\Delta_c$. \revE{\revH{At half filling the symmetric nFL solution} becomes unstable when the quartet coupling exceeds $J/\sqrt3$, with $J$ the number-conserving coupling.} \revE{\revF{Away from half filling,} \revZ{in the narrower of the two nFL regimes of our numerics,} the homogeneous lattice solution \revF{similarly} has negative compressibility\revI{ before $\Delta_c$ is reached}, \revF{and} a first-order transition preempts the disappearance of the Fermi surface.} \revZ{In the wider one, the compressibility stays positive until the Fermi surface vanishes.}

We formulate the Luttinger relation with a quartet term in Sec.~\ref{sec:LW}, evaluate it at weak coupling in Sec.~\ref{sec:weak} and in the lattice SYK$_{4e}$ model in Sec.~\ref{sec:strong}, \revF{and discuss the results} in Sec.~\ref{sec:conc}.

\section{Luttinger relation with a quartet term}\label{sec:LW}
We consider spin-$1/2$ fermions $c_{{\bf k}\sigma}$ with a Hamiltonian $H=H_0+H_{\rm int}$, where $H_0=\sum_{{\bf k}\sigma}\xi_{\bf k}c^\dagger_{{\bf k}\sigma}c_{{\bf k}\sigma}$ and $\xi_{\bf k}$ is the dispersion measured from the chemical potential. Besides number-conserving interactions, $H_{\rm int}$ contains a quartet term, which creates or annihilates four fermions. Under $c\to e^{i\alpha}c$ the number-conserving terms are invariant, while the quartet term is invariant only for $\alpha\in\frac{\pi}{2}\mathbb{Z}$, so the $U(1)$ symmetry is reduced to $\mathbb{Z}_4$. The $\mathbb{Z}_4$ operation $c\to ic$ changes the sign of $c\,c$, so the anomalous propagator $\langle c\,c\rangle$ vanishes as long as $\mathbb{Z}_4$ is unbroken, and the normal Green's function
\begin{align}
  G(\tau,{\bf k})=-\big\langle T_\tau\, c_{{\bf k}\sigma}(\tau)\,c^\dagger_{{\bf k}\sigma}(0)\big\rangle,\qquad c(\tau)=e^{H\tau}c\,e^{-H\tau},
\end{align}
describes the single-particle properties. Its Fourier transform $G(\omega,{\bf k})=\int d\tau\, e^{i\omega\tau}G(\tau,{\bf k})$ defines the self-energy through $G^{-1}(\omega,{\bf k})=i\omega-\xi_{\bf k}-\Sigma(\omega,{\bf k})$.

Following Luttinger~\cite{Luttinger1960Ground, Luttinger1960Fermi}, we write the density as
\begin{align}
  n= & \int_{\omega, {\bf k}} G(\omega, {\bf k}) e^{i\omega 0^+} \nonumber\\
  =   & -i\int_{\omega, {\bf k}} \partial_\omega[G^{-1}(\omega,{\bf k})+\Sigma(\omega,{\bf k})] G(\omega, {\bf k}) e^{i\omega 0^+} ,
\end{align}
so that $n = I_1 + I_2$, with
\begin{align}
  I_1 & = - i\int_{\omega, {\bf k}} \partial_\omega \ln G^{-1}(\omega, {\bf k}) e^{i\omega 0^+}, \nonumber \\
  I_2 & = -i \int_{\omega, {\bf k}} G(\omega, {\bf k}) \partial_\omega \Sigma(\omega, {\bf k}) \nonumber\\
      & = i \int_{\omega, {\bf k}} \Sigma(\omega, {\bf k})\partial_\omega G(\omega, {\bf k}).
  \label{N}
\end{align}
Here $\int_{\omega,{\bf k}} \equiv \sum_{\sigma}\int \frac{d\omega}{2\pi}\int \frac{d{\bf k}}{(2\pi)^d}$, so that $n$ and $V_{\rm FS}=2\,\vol(\mathrm{FS})/(2\pi)^d$ both count both spins. The convergence factor is needed only in $I_1$, since the integrand of $I_2$ decays as $\omega^{-2}$. If $\Sigma$ is regular at low frequency and $\Imm\Sigma^R(0,{\bf k})=0$, \revE{the frequency integral in $I_1$ is a winding number} at every ${\bf k}$, and $I_1=V_{\rm FS}$~\cite{Luttinger1960Fermi, Seki2017Topological}.

The Luttinger--Ward functional $Y[G]$ is the sum of closed skeleton diagrams built from the interaction vertices and full Green's function lines. It generates the self-energy, $\delta Y/\delta G(\omega,{\bf k})=\Sigma(\omega,{\bf k})$. Substituting this into \revH{the last form of} $I_2$ and using \revH{$\partial_\epsilon G(\omega+\epsilon,{\bf k})|_{\epsilon=0}=\partial_\omega G(\omega,{\bf k})$}, we obtain
\begin{align}
  n-V_{\rm FS}=I_2 = i \frac{d}{d\epsilon} Y[G(\omega+\epsilon, {\bf k})] \bigg|_{\epsilon=0},
  \label{eq:I2_variation}
\end{align}
the response of $Y$ to a uniform shift of the frequency of every line, with the vertices held fixed. \revG{Eq.}~\eqref{eq:I2_variation} and the observation that a quartet term makes $I_2$ nonzero were given in Ref.~\cite{Gnezdilov2022Solvable}.

\begin{figure}[t]
  \centering
  \includegraphics[width=\linewidth]{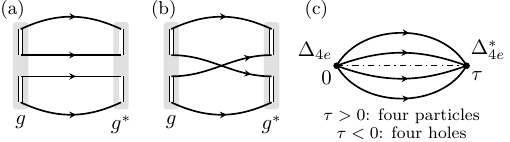}
  \caption{\label{fig:LW} Diagrams of the Luttinger--Ward functional that contribute to $I_2$. (a) Direct and (b) exchange terms at second order in the weak-coupling vertex of Eq.~\eqref{S_wc}; solid lines are fermion propagators, and each shaded bar is a quartet vertex $g$ or $g^*$, drawn as two pairs (double lines). (c) Quartet melon diagram of the lattice SYK$_{4e}$ model, Eq.~\eqref{eq:YD}. \revE{The dash-dotted line is the average over the random quartet couplings.} For $\tau>0$ the four lines propagate four particles from the vertex at $0$ to the vertex at $\tau$, and for $\tau<0$ four holes.}
\end{figure}

In imaginary time, $G(\omega+\epsilon)$ is the transform of $e^{i\epsilon\tau}G(\tau)$, so a line running from time $\tau'$ to time $\tau$ acquires the factor $e^{i\epsilon(\tau-\tau')}$. In a diagram of $Y$ the factors combine into $\prod_v e^{-i\epsilon q_v\tau_v}$, where $q_v$ is the number of fermions created minus the number annihilated at the vertex $v$ at time $\tau_v$. For a number-conserving vertex $q_v=0$, every diagram is invariant, and $I_2=0$, as emphasized in Ref.~\cite{Coleman2005Sum}. \revAN{With $I_1=V_{\rm FS}$, this is Luttinger's theorem, $n=V_{\rm FS}$~\cite{Luttinger1960Ground, Luttinger1960Fermi}: the shift is generated by the conserved particle number, so interactions can deform the Fermi surface but not change the volume it encloses.} A quartet vertex has $q_v=\pm4$, so the four lines attached to it carry the phase $e^{\mp4i\epsilon\tau_v}$, and $I_2$ is no longer forced to vanish \revY{(Fig.~\ref{fig:LW})}. This factor of $4$, the charge of the vertex, enters every result for $I_2$ below.

When $G$ and $\Sigma$ have power-law singularities at zero frequency, a boundary term separates the density from $I_1$ even with $U(1)$ symmetry~\cite{Africani2026Non}, as in \revE{the SYK nFL}~\cite{Georges2001Quantum, Gu2020Notes}. We apply Eq.~\eqref{eq:I2_variation} only where the self-energy is regular at low frequency. The existence of a finite $Y$ also distinguishes the problem from Refs.~\cite{Dave2013Absence, LaNave2025Luttinger}, where $I_1$ and the density differ because $Y$ diverges, a divergence associated with zeros of $G$~\cite{Dzyaloshinskii2003Some, Rosch2007Breakdown}. For a charge-$2e$ superconductor described by the normal Green's function alone, the self-energy $|\Delta|^2/(i\omega+\xi_{-{\bf k}})$ is singular and makes $Y[G]$ multivalued, as for the spin-density-wave state of Ref.~\cite{Altshuler1998Luttinger}. \revAT{In a mean-field treatment of the Holstein model, a condensate that mixes the fermions with an auxiliary fermion likewise gives the Green's function zeros and a Fermi volume smaller than the density~\cite{Prokofev2026Limits, Chubukov2026Breakdown}.}

\section{\revH{Fermi-volume correction at weak coupling}}\label{sec:weak}

At weak coupling, we consider the Hamiltonian
\begin{align}
  H & = \sum_{\sigma=\uparrow,\downarrow}\sum_{\bf k}\xi_{\bf k}\,c^\dagger_{{\bf k}\sigma}c_{{\bf k}\sigma}+H_{\rm int}, \nonumber\\
  H_{\rm int} & = \revX{\frac{1}{\mathcal{A}}}\sum_{\bf q} g_{\bf q}\,P^\dagger_{\bf q}P^\dagger_{-{\bf q}}+{\rm H.c.}, \label{S_wc}
\end{align}
where \revX{$\mathcal{A}$ is the area of the system,} $P^\dagger_{\bf q}=\sum_{\bf k}c^\dagger_{{\bf k}+{\bf q}/2\,\uparrow}c^\dagger_{-{\bf k}+{\bf q}/2\,\downarrow}$ creates a spin-singlet pair of total momentum ${\bf q}$ and $\xi_{\bf k}=k^2/2m-\epsilon_F$. The vertex is $g_{\bf q}=k_F^{-2}\Delta_{4e}$ for $|{\bf q}|<\Lambda/v_F$ and zero otherwise. It restricts the center-of-mass momentum of each pair and leaves the relative momentum unrestricted. We restrict every fermion momentum to $|{\bf k}|\le K$, so that the band top lies at $\epsilon_{\rm top}\equiv K^2/2m-\epsilon_F$ above the Fermi level. \revZ{The two scales play different roles. The two fermions of a pair with $v_F|{\bf q}|<\Lambda$ differ in energy by less than $\Lambda$, so for $\Lambda\ll\epsilon_F$ the vertex pairs nearly time-reversed fermions, as a uniform condensate of pairs of Cooper pairs does~\cite{Berg2009Charge, Radzihovsky2009Quantum, Jiang2017Charge, Fernandes2021Charge4e, Jian2021Charge, Zhou2022Chern, Liu2023Charge, Hecker2023Cascade, Wu2024dwave}. $K$, in contrast, is not a cutoff of the vertex but the edge of the band: because the relative momentum is unrestricted, the pair energies extend over the whole band, so $\epsilon_{\rm top}$ is of order $\epsilon_F$, and larger than $\epsilon_F$ when the Fermi level lies below the band center.} $\nu_0=m/(2\pi)$ denotes the density of states per spin.

\revE{We take the vertex static}\revH{, so that} $n=\langle c^\dagger c\rangle$ and Sec.~\ref{sec:LW} applies directly. \revAA{Since $H_{\rm int}$ changes the particle number by four, $n$ is not a good quantum number; it denotes the ground-state expectation value fixed by the chemical potential.}

In perturbation theory in $\Delta_{4e}$ the self-energy is regular, and $\Imm \Sigma^R(0,{\bf k})=0$ still holds: through the quartet vertex a fermion of energy $\omega$ can decay only into three holes, whose phase space vanishes as $\omega\to0$. Hence $I_1=V_{\rm FS}$. At second order in $\Delta_{4e}$, $Y$ has a direct and an exchange term [Fig.~\ref{fig:LW}(a) and (b)]. Evaluating Eq.~\eqref{eq:I2_variation} with free lines \revH{(Appendix~\ref{app:GS})}, we find
\begin{align}
  n - V_{\rm FS} & = I_2^{(a)}+I_2^{(b)},\label{eq:J4}\\
  I_2^{(a)} & = 8\int_{{\bf k}_1{\bf k}_2{\bf k}_3}|g_{{\bf k}_1+{\bf k}_2}|^2\,\frac{\Theta_{4p}-\Theta_{4h}}{E_4^2},\nonumber\\
  I_2^{(b)} & = -8\int_{{\bf k}_1{\bf k}_2{\bf k}_3}g_{{\bf k}_1+{\bf k}_2}^*g_{{\bf k}_2+{\bf k}_3}\,\frac{\Theta_{4p}-\Theta_{4h}}{E_4^2}, \nonumber
\end{align}
where $\int_{\bf k}\equiv\int d{\bf k}/(2\pi)^2$, ${\bf k}_4=-{\bf k}_1-{\bf k}_2-{\bf k}_3$, $E_4=\sum_{i=1}^4\xi_{{\bf k}_i}$, and $\Theta_{4p}$ ($\Theta_{4h}$) is $1$ when all four momenta lie outside (inside) the Fermi sea and $0$ otherwise. The correction \revAN{$n-V_{\rm FS}$} is a $1/E_4^2$-weighted difference between four-particle and four-hole phase space. The exchange term contributes at relative order $(\Lambda/\epsilon_F)^2$ (Appendix~\ref{app:GS}).

\revG{For $\Lambda\ll\epsilon_F$, Eq.~\eqref{eq:J4} evaluates to (Appendix~\ref{app:GS})}
\begin{align}
  n-V_{\rm FS}=\frac{\nu_0^2}{2\pi}\,\frac{|\Delta_{4e}|^2}{k_F^4}\,\frac{\Lambda^2}{v_F^2}\,\ln\frac{\epsilon_{\rm top}}{\epsilon_F}\,\Big[1+O\Big(\frac{\Lambda}{\epsilon_F}\Big)\Big].\label{eq:weak_result}
\end{align}
The leading term is positive, i.e., the Fermi surface encloses a volume smaller than the density, when the band top lies farther above the Fermi level than the band bottom below it, and negative otherwise. Because the relative momentum is unrestricted, the correction grows as $\ln\epsilon_{\rm top}$ when $K$ is raised, so it is sensitive to the ultraviolet.

\revE{Guo}~\cite{Guo2026Fermi} \revB{considers four distinguishable fermion species, for which the exchange term (b) is absent, and studies the state without pair condensation.} \revE{The vertex of Ref.~\cite{Guo2026Fermi} has a Gaussian form factor that restricts the relative momentum within each pair to a \revH{finite} width and leaves the center-of-mass momentum free. In two dimensions at $K=2k_F$, where Eq.~\eqref{eq:weak_result} is positive, the sign \revH{found there} is opposite when \revE{the width is at most} $\gKapC\,k_F$, and \revG{otherwise} agrees with ours.}

\revE{The same vertex also induces charge-$2e$ pairing.} A mean-field decoupling of Eq.~\eqref{S_wc} replaces either pair operator by its expectation value. With the pairing term $-\sum_{\bf k}[D_{\bf k}c^\dagger_{{\bf k}\uparrow}c^\dagger_{-{\bf k}\downarrow}+{\rm H.c.}]$ and $F_{\bf k}=\langle c_{-{\bf k}\downarrow}c_{{\bf k}\uparrow}\rangle$, the linearized gap equation is
\begin{align}
  D_{\bf k}=2\int_{{\bf k}'}\big[g_0-g_{{\bf k}-{\bf k}'}\big]F^*_{{\bf k}'},\qquad F_{\bf k}=\frac{\tanh(\xi_{\bf k}/2T)}{2\xi_{\bf k}}\,D_{\bf k},\label{eq:gap}
\end{align}
where $g_0=k_F^{-2}\Delta_{4e}$ and $g_{{\bf k}-{\bf k}'}$ is the exchange contraction. Because $D\mapsto F^*$ is antilinear, the induced pair field has its phase locked to half that of $\Delta_{4e}$, up to the residual $\mathbb{Z}_4$ operation $c\to ic$. The kernel contains a Cooper logarithm for any $\Delta_{4e}\neq0$, and to leading logarithmic accuracy the uniform $s$-wave channel becomes unstable at
\begin{align}
  T_{\rm pair}=\frac{2e^{\gamma}}{\pi}\sqrt{\epsilon_F\epsilon_{\rm top}}\,\exp\Big[-\frac{k_F^2}{2\nu_0|\Delta_{4e}|}\Big]\revH{,}\label{eq:Tpair}
\end{align}
with $\gamma$ Euler's constant\revH{, as in Ref.~\cite{Guo2026Fermi}}. Below $T_{\rm pair}$ the model is a charge-$2e$ condensate with a gapped Fermi surface, so Eqs.~\eqref{eq:J4}--\eqref{eq:weak_result} describe the state without charge-$2e$ pairing, for $T_{\rm pair}<T\ll\Lambda$.

\section{Lattice SYK$_{4e}$ model}\label{sec:strong}

\subsection{Model}

We consider a two-dimensional lattice version of the SYK$_{4e}$ model of Ref.~\cite{Gnezdilov2022Solvable}, with $N$ flavors of spin-$1/2$ fermions and nearest-neighbor hopping $t$ on a square lattice of lattice constant $a=1$. Its Hamiltonian is
\begin{align}
  H \! =         & H_0 + H_{\rm int}, \nonumber\\
  H_0 \!=        & - t \sum_{i=1}^N  \sum_{\langle {\bf r r'} \rangle} \(\Psi_{{\bf r}i}^\dag  \Psi_{{\bf r}' i}  + {\rm H.c.}\) - \mu\sum_{i=1}^N\sum_{\bf r}\Psi_{{\bf r}i}^\dag  \Psi_{{\bf r} i}, \label{H_lat} \\ \nonumber
  H_{\rm int}\!= & \frac{1}{N^{3/2}} \! \sum_{\lbrace ijkl \rbrace} \!   \sum_{\bf r}  \Big( J_{ijkl} \Psi^\dag_{\mathbf{r} i} i \sigma_y (\Psi_{\mathbf{r}j}^\dag)^T   \Psi_{\mathbf{r} k}^T i \sigma_y^T \Psi_{\mathbf{r} l} \\
                 & + \!\Delta_{4e,ijkl}  \Psi^\dag_{\mathbf{r} i} i \sigma_y (\Psi_{\mathbf{r} j}^\dag)^T    \Psi^\dag_{\mathbf{r} k} i \sigma_y (\Psi_{\mathbf{r} l}^\dag)^T \!\!+\! {\rm H.c.} \Big),\! \label{H_SYK4e}
\end{align}
where $\Psi_{\mathbf{r} i} = (\psi_{\mathbf{r} i\uparrow} , \, \psi_{\mathbf{r} i\downarrow})^T$, $\sum_{\lbrace ijkl \rbrace} = \sum_{i<j,k<l,i<k}^N$, and $\mu$ is the chemical potential. The couplings $J_{ijkl}$ and $\Delta_{4e,ijkl}$ are the same on every site and are drawn independently from Gaussian distributions with zero mean and variances $\overline{J_{ijkl}^2}=J^2$, $\overline{\Delta_{4e,ijkl}^2}=\Delta_{4e}^2$, and $\overline{J_{ijkl} \Delta_{4e,ijkl}}=0$. The \revL{$J$ term conserves particle number, and the $\Delta_{4e}$ term} creates or annihilates two singlet pairs. At large $N$, the kernel of the linearized equation for a charge-$2e$ order parameter is proportional to $\overline{J_{ijkl}\Delta_{4e,ijkl}}$ and vanishes~\cite{Gnezdilov2022Solvable}, unlike \revL{for the vertex of Sec.~\ref{sec:weak} and} in other SYK-type models~\cite{Esterlis2019Cooper, Wang2020Solvable, Chowdhury2020Intrinsic}, so the model has no charge-$2e$ pairing.

At large $N$, the Green's function $G(\tau,{\bf r})=-\langle T_\tau\psi_{{\bf r}i\sigma}(\tau)\psi^\dagger_{{\bf 0}i\sigma}(0)\rangle$ and the self-energy satisfy the Schwinger--Dyson equations~\cite{Sachdev1993Gapless, Kitaev2015Simple, Gnezdilov2022Solvable}
\begin{align}
  G(i \omega_n, {\bf k}) & = \frac{1}{i\omega_n - \epsilon_{\bf k} + \mu - \Sigma(i\omega_n, {\bf k})}, \label{SD1}      \\
  \Sigma(\tau, {\bf r})  & = - J^2 G(\tau, {\bf r})^2 G(-\tau, {\bf r}) - \Delta_{4e}^2 G(-\tau, {\bf r})^3, \label{SD2}
\end{align}
with $\epsilon_{\bf k} = -2 t (\cos k_x + \cos k_y)$. Because the couplings are the same on every site, the self-energy depends on the separation ${\bf r}$, and $\Sigma(i\omega_n,{\bf k})$ depends on ${\bf k}$~\cite{Chowdhury2018Translationally}. In the quartet term of Eq.~\eqref{SD2} the external fermion is created together with three partners, so all three internal lines run backward in time. The density $n=2G(0^-,{\bf 0})$ is per site and flavor and counts both spins, so half filling is $n=1$. With $U=\sqrt{J^2+\Delta_{4e}^2}$ and the bandwidth $W=8t$, the interactions renormalize the bandwidth to $W^*=W^2/U$. For $W\ll U$ the model is a heavy Fermi liquid at $|\omega|\ll W^*$ and an \revE{nFL} at $W^*\ll|\omega|\ll U$~\cite{Chowdhury2018Translationally, Gnezdilov2022Solvable}. \revL{We take $W\ll U$ throughout.} Below $W^*$ the self-energy is regular at low frequency\revL{ and $\mathrm{Im}\,\Sigma^R(0,{\bf k})=0$, since the phase space for decay vanishes at $\omega\to0$}, so Eq.~\eqref{eq:I2_variation} applies.

\subsection{Closed form of $I_2$}

At large $N$ the Luttinger--Ward functional consists of the two melon diagrams that generate Eq.~\eqref{SD2}. \revL{Only its quartet part changes under the shift of Sec.~\ref{sec:LW}, since the number-conserving vertices have $q_v=0$. It reads}
\begin{align}
  Y_\Delta=-\frac{\Delta_{4e}^2}{2}\sum_{\bf r}\int d\tau\,G(\tau,{\bf r})^4,\label{eq:YD}
\end{align}
where $G^4\equiv G_\uparrow^2G_\downarrow^2$, so that $\delta Y_\Delta/\delta G_\sigma$ reproduces the second term of Eq.~\eqref{SD2} at $G_\uparrow=G_\downarrow=G$. The vertex at time $0$ creates the four fermions that the vertex at $\tau$ annihilates [Fig.~\ref{fig:LW}(c)], so under the shift of Sec.~\ref{sec:LW} the integrand acquires $e^{4i\epsilon\tau}$, and Eq.~\eqref{eq:I2_variation} gives, at $T=0$,
\begin{align}
  n-V_{\rm FS}=2\Delta_{4e}^2\sum_{\bf r}\int_{-\infty}^{\infty}d\tau\,\tau\,G(\tau,{\bf r})^4 .\label{eq:I2lat}
\end{align}
\revG{Eq.}~\eqref{eq:I2lat} is exact at large $N$. \revL{To compare it with Eq.~\eqref{eq:J4}, we use} the local spectral function $A(\omega)\ge0$\revL{:} $G(\tau,{\bf 0})=-\int_0^\infty d\omega\,A(\omega)e^{-\omega\tau}$ for $\tau>0$ \revH{and $\int_{-\infty}^0 d\omega\,A(\omega)e^{-\omega\tau}$ for $\tau<0$}, and $\int_0^\infty d\tau\,\tau e^{-E\tau}=1/E^2$ \revH{for $E>0$}. The local term of Eq.~\eqref{eq:I2lat} is therefore
\begin{align}
  & \revL{2\Delta_{4e}^2\int_{-\infty}^{\infty}d\tau\,\tau\,G(\tau,{\bf 0})^4}\nonumber\\
  & \quad\mathrel{\revL{=}}2\Delta_{4e}^2\left[\int_{\omega_i>0}-\int_{\omega_i<0}\right]\prod_{i=1}^4 A(\omega_i)\,d\omega_i\,\frac{1}{E^2},\label{eq:I2loc}
\end{align}
\revL{with $E=\sum_{i=1}^4\omega_i$:} the same $1/E^2$-weighted imbalance between four-particle and four-hole states as Eq.~\eqref{eq:J4}, with dressed spectral functions in place of free ones. \revG{Eqs.}~\eqref{SD1}--\eqref{SD2} are invariant under $G(\tau,{\bf r})\to-(-1)^{r_x+r_y}G(-\tau,{\bf r})$, $\mu\to-\mu$, which takes $n\to2-n$ and $V_{\rm FS}\to2-V_{\rm FS}$. Hence $n-V_{\rm FS}$ is odd about half filling.

\subsection{\revE{nFL} window}

For $W\ll U$ the integrand of Eq.~\eqref{eq:I2lat} has three regimes in $\tau$. At $\tau\lesssim1/U$ and at $\tau\gtrsim1/W^*$ the integral is of order $1/U^2$ and carries no large parameter, and the terms with ${\bf r}\neq{\bf 0}$ are suppressed by powers of $t/U$\revL{. The large logarithm therefore comes from} the window $1/U\ll|\tau|\ll1/W^*$\revL{, where we need only the local Green's function. There} each site behaves as an isolated SYK$_{4e}$ dot, and the local Green's function is conformal. \revI{It is helpful to start from $\Delta_{4e}=0$, where the window is described by the known nFL solution of the complex SYK model, and then follow how the quartet term changes it. At $\Delta_{4e}=0$} the Dyson equation \revL{for the local functions, with $|\omega|$ and $W$ negligible against $|\Sigma(i\omega)|$ in the window, reduces} to $G(i\omega)\Sigma(i\omega)=-1$, which is solved by
\begin{align}
  G(\tau,{\bf 0})=\begin{cases}-A_+\,\tau^{-1/2}, & \tau>0,\\ \;\;\,A_-\,|\tau|^{-1/2}, & \tau<0,\end{cases}\label{ansatz}
\end{align}
with $A_\pm=B\sin(\pi/4\pm\theta)$ and $B^4=1/(\pi J^2\cos2\theta)$~\cite{Sachdev1993Gapless, Georges2001Quantum, Gu2020Notes}. The angle $\theta\in(-\pi/4,\pi/4)$ measures the particle-hole asymmetry of the spectrum. It is a free parameter of the \revE{nFL} equations and is set by the density through the Georges--Parcollet--Sachdev relation~\cite{Georges2001Quantum, Gu2020Notes}
\begin{align}
  n=n(\theta)\equiv1-\frac{2\theta}{\pi}-\frac{\sin2\theta}{2}, \label{GPS}
\end{align}
so that $\theta>0$ for $n<1$. On the lattice we use Eq.~\eqref{GPS} with the lattice density, which holds up to corrections of order $W/U$. This asymmetric \revE{nFL} regime of lattice SYK models was discussed in Ref.~\cite{Chowdhury2018Translationally}.

\subsection{\revX{Fermi-volume correction at leading order}}\label{sec:lead}

\revL{At leading order in $\Delta_{4e}$, Eq.~\eqref{eq:I2lat} is evaluated with the solution at $\Delta_{4e}=0$, Eq.~\eqref{ansatz} with the angle $\theta_0$ that Eq.~\eqref{GPS} assigns to $n$.} In the window, $\tau\,G(\tau,{\bf 0})^4=\pm A_\pm^4/|\tau|$ for $\tau\gtrless0$, so the window contributes a logarithm of its width to Eq.~\eqref{eq:I2lat}. With $A_+^4-A_-^4=B^4\sin2\theta=\tan2\theta/(\pi J^2)$,
\begin{align}
  n-V_{\rm FS}=\frac{2\Delta_{4e}^2}{\pi J^2}\,\tan2\theta_0\,L,\qquad L=\ln\frac{J}{W^*},\label{eq:LL}
\end{align}
where $W^*=W^2/J$ at this order. The parts of Eq.~\eqref{eq:I2lat} outside the window carry no logarithm, so Eq.~\eqref{eq:LL} is the leading term for $L\gg1$, with corrections of relative order $1/L$. The sign is set by the filling: $n-V_{\rm FS}>0$ below half filling and $<0$ above. The band enters only through the scale $W^*$ at which the logarithm stops and through the non-logarithmic remainder\revL{, not through the coefficient of the logarithm}. The logarithm arises because the \revE{nFL} spectral function is asymmetric with the same sign at every energy between $W^*$ and $J$, so each decade of energy contributes equally to the imbalance. \revL{Eq.~\eqref{eq:LL}, first order in $(\Delta_{4e}^2/J^2)L$,} \revL{fails}\revX{, as we shall see,} when $(\Delta_{4e}^2/J^2)L$ is of order one.

\subsection{\revX{Fermi-volume correction from the flow of the asymmetry angle}}\label{sec:flow}

\revL{To follow the Fermi-surface volume to $(\Delta_{4e}^2/J^2)L$ of order one,} we first show that a constant angle cannot solve the Dyson equation at $\Delta_{4e}\neq0$, \revL{then} allow $\theta$ to vary with time inside the window, working at leading order in $\Delta_{4e}^2/J^2$ at each scale, \revL{and finally evaluate Eq.~\eqref{eq:I2lat} with it. Throughout, we assume that the nFL solution with this angle stays stable at every scale.}

In the window the Dyson equation for the local functions, $G(i\omega)\Sigma(i\omega)=-1$, must hold at every frequency $\omega$. \revL{With} Eq.~\eqref{ansatz}, Eq.~\eqref{SD2} gives $\Sigma(\tau)=-S_+\tau^{-3/2}$ for $\tau>0$ and $S_-|\tau|^{-3/2}$ for $\tau<0$, with
\begin{align}
  S_+=J^2A_+^2A_-+\Delta_{4e}^2A_-^3,\qquad S_-=J^2A_-^2A_++\Delta_{4e}^2A_+^3. \label{SigD}
\end{align}
\revE{The quartet term contributes $\Delta_{4e}^2A_\mp^3$ because $G(-\tau)^3$ carries the hole amplitude for $\tau>0$ and the particle amplitude for $\tau<0$. \revL{We write $s=\operatorname{sgn}\omega$. The} one-sided transform $\int_0^\infty d\tau\,e^{i\omega\tau}\tau^{-a}=\Gamma(1-a)|\omega|^{a-1}e^{i\frac{\pi}{2}(1-a)s}$ gives\revI{, for the product of the two transforms at the same $\omega$,}}
\begin{align}
  & \revI{G(i\omega)\Sigma(i\omega)}=\revH{-}2\pi\Big[A_+S_++A_-S_-\nonumber\\
  & \quad-i\,s\,(A_+S_--A_-S_+)\Big].\label{GSconf}
\end{align}
\revE{The real part of $\revI{G(i\omega)\Sigma(i\omega)}=-1$ fixes $B^4=1/(\pi U^2\cos2\theta)$\revL{, with $U=\sqrt{J^2+\Delta_{4e}^2}$,} for every $\theta$. The imaginary part requires $A_+S_--A_-S_+=0$. At $\Delta_{4e}=0$ this holds for every $\theta$, which gives the family of nFL solutions labelled by the density. At $\Delta_{4e}\neq0$ the imaginary part leaves}
\begin{align}
  A_+S_--A_-S_+ & =\Delta_{4e}^2\left(A_+^4-A_-^4\right)\revI{=\Delta_{4e}^2B^4\sin2\theta}\nonumber\\
  & =\frac{\Delta_{4e}^2\tan2\theta}{\pi U^2}, \label{obstr}
\end{align}
\revE{\revI{the combination that enters Eq.~\eqref{eq:LL}. It} vanishes only at $\theta=0$, so a scale-invariant solution with $\Delta_{4e}\neq0$ has $\theta=0$. Away from half filling Eq.~\eqref{GPS} requires $\theta\neq0$ at the high-energy end of the window, so $\theta$ must vary inside it.}

\revE{The quartet term has the same scaling dimension as the $J$ term, so its effect on $\theta$ accumulates per unit of $\ln\tau$. \revI{We therefore make the ansatz that $G$ keeps the form of Eq.~\eqref{ansatz}, with an angle and an amplitude that vary slowly with $\ell=\ln(J|\tau|)$,}}
\begin{align}
  G(\tau,{\bf 0})&=\begin{cases}-A_+(\ell)\,\tau^{-1/2}, & \tau>0,\\ \;\;\,A_-(\ell)\,|\tau|^{-1/2}, & \tau<0,\end{cases}\nonumber\\
  A_\pm(\ell)&=B(\ell)\sin\Big(\frac{\pi}{4}\pm\theta(\ell)\Big),\label{ansatzflow}
\end{align}
\revE{\revI{where $\ell$ runs from $0$ to $L=\ln(J/W^*)$ across the window, with $W^*=W^2/J$ at leading order in $\Delta_{4e}^2/J^2$. Slow means $|d\theta/d\ell|\ll1$\revL{; by Eq.~\eqref{eq:flow} below, this holds except where $\pi/4-|\theta|\lesssim\Delta_{4e}^2/J^2$, a stretch of $\ell$ of width of order $\Delta_{4e}^2/J^2$ at the end of the flow}.} Because $\Sigma(\tau)$ \revL{involves $G$ only at $\pm\tau$}, $S_\pm(\ell)$ follows from Eq.~\eqref{SigD} at the same $\ell$.

\revK{We now find how fast $\theta$ must vary for the Dyson equation to hold. With a constant angle, the imaginary part of $G(i\omega)\Sigma(i\omega)=-1$ fails by Eq.~\eqref{obstr}. A slowly varying angle adds to it terms proportional to $d\theta/d\ell$, and requiring them to cancel Eq.~\eqref{obstr} gives $d\theta/d\ell$. These terms come from the Fourier transform of a power law \revL{$\tau^{-a}$} with a slowly varying amplitude. For a slowly varying function $f$, which stands for $A_\pm$ or $S_\pm$,} we expand $f(\ln J\tau)$ about $\ell_\omega=\ln(J/|\omega|)$ and, for the term linear in $\ln\tau$, differentiate the transform with respect to $a$\revL{, with $s=\operatorname{sgn}\omega$ as in Eq.~\eqref{GSconf}}:}
\begin{align}
  & \int_0^\infty d\tau\,e^{i\omega\tau}\,\tau^{-a}f(\ln J\tau)= \Gamma(1-a)\,|\omega|^{a-1}e^{\,i\frac{\pi}{2}(1-a)s} \nonumber\\
  & \quad\times\Big[f(\ell_\omega)+f'(\ell_\omega)\Big(\psi(1-a)+\frac{i\pi s}{2}\Big)\Big], \label{FTslow}
\end{align}
\revE{up to terms with $f''$, where $\psi$ is the digamma function. We apply Eq.~\eqref{FTslow} to $G$\revL{, corresponding to $a=\tfrac12$, and to $\Sigma$, corresponding to $a=\tfrac32$,} and expand $\revI{G(i\omega)\Sigma(i\omega)}=-1$ to first order in $d/d\ell$. \revL{The derivative terms must cancel Eq.~\eqref{obstr}, which is of order $\Delta_{4e}^2$, so they} are needed only at $\Delta_{4e}=0$.} \revH{For $\tau<0$ the substitution $\tau\to-\tau$ turns the transform into Eq.~\eqref{FTslow} with $s\to-s$. For $a=\tfrac32$ the transform is defined by continuation in $a$; the part that diverges at short times does not depend on $\omega$ and shifts $\mu$. With $\Gamma(\tfrac12)=\sqrt\pi$, $\Gamma(-\tfrac12)=-2\sqrt\pi$, and primes denoting $d/d\ell$ at $\ell_\omega$, \revL{Eq.~\eqref{ansatzflow}} and $\Sigma(\tau)$ above give}
\begin{align}
  G(i\omega)      & =\sqrt\pi\,|\omega|^{-1/2}\Big[g\revL{(\omega)}+\psi(\tfrac12)\,g'\revL{(\omega)}+\frac{i\pi s}{2}\,h\revL{(\omega)}\Big],\nonumber\\
  \Sigma(i\omega) & =-2\sqrt\pi\,|\omega|^{1/2}\Big[\sigma\revL{(\omega)}+\psi(-\tfrac12)\,\sigma'\revL{(\omega)}\nonumber\\
  & \quad+\frac{i\pi s}{2}\,k\revL{(\omega)}\Big],\label{eq:GSslow}
\end{align}
\revH{with}
\begin{align}
  g\revL{(\omega)}      & =-e^{i\pi s/4}A_+\revL{(\ell_\omega)}+e^{-i\pi s/4}A_-\revL{(\ell_\omega)},\nonumber\\
  h\revL{(\omega)}      & =-e^{i\pi s/4}A_+'\revL{(\ell_\omega)}-e^{-i\pi s/4}A_-'\revL{(\ell_\omega)},\nonumber\\
  \sigma\revL{(\omega)} & =-e^{-i\pi s/4}S_+\revL{(\ell_\omega)}+e^{i\pi s/4}S_-\revL{(\ell_\omega)},\nonumber\\
  k\revL{(\omega)}      & =-e^{-i\pi s/4}S_+'\revL{(\ell_\omega)}-e^{i\pi s/4}S_-'\revL{(\ell_\omega)}.\label{eq:ghsk}
\end{align}
\revH{The digamma values are $\psi(\tfrac12)=-\gamma-2\ln2$\revL{, with $\gamma$ Euler's constant,} and $\psi(-\tfrac12)=\psi(\tfrac12)+2$. Inserting the latter, the product to first order in $d/d\ell$\revL{, with every function at $\omega$,} is}
\begin{align}
  & \revI{G(i\omega)\Sigma(i\omega)}=-2\pi\Big[g\sigma+\psi(\tfrac12)\,(g\sigma)'\nonumber\\
  & \quad+2\,g\sigma'+\frac{i\pi s}{2}\,(h\sigma+gk)\Big].\label{eq:GSprod}
\end{align}
\revH{The first term \revL{of Eq.~\eqref{eq:GSprod}}, $g\sigma$, is the bracket of Eq.~\eqref{GSconf}. At $\Delta_{4e}=0$ its imaginary part vanishes for any $A_\pm$, and the real part of $\revI{G(i\omega)\Sigma(i\omega)}=-1$ fixes $\Ree(g\sigma)=1/(2\pi)$, that is $B^4=1/(\pi J^2\cos2\theta(\ell))$, at every $\ell$ up to terms of first order in $d/d\ell$. Hence $(g\sigma)'$ is of second order, and the common constant $\psi(\tfrac12)$ drops out. The factor $2$ in the third term \revL{of Eq.~\eqref{eq:GSprod}} is $\psi(-\tfrac12)-\psi(\tfrac12)$. Multiplying out $g\sigma'$, $h\sigma$ and $gk$ \revL{with Eq.~\eqref{eq:ghsk} gives}}
\begin{align}
  & \revL{\Imm\Big[2\,g\sigma'+\frac{i\pi s}{2}\,(h\sigma+gk)\Big]}\nonumber\\
  & \quad\mathrel{\revL{=}}-2s\left(A_+S_-'-A_-S_+'\right)+\frac{\pi s}{2}\left(A_+S_+-A_-S_-\right)'.\label{eq:ImD}
\end{align}
\revH{At $\Delta_{4e}=0$, $S_\pm=J^2A_\pm^2A_\mp$, and $A_\pm=B\sin(\pi/4\pm\theta)$ gives $A_+A_-=\tfrac12B^2\cos2\theta$, $A_+^2-A_-^2=B^2\sin2\theta$ and $A_+A_-'-A_-A_+'=-B^2\theta'$, in which $B'$ cancels. With $B^4=1/(\pi J^2\cos2\theta)$,}
\begin{align}
  A_+S_-'-A_-S_+' & =J^2A_+A_-\left(A_+A_-'-A_-A_+'\right)=-\frac{\theta'}{2\pi},\nonumber\\
  A_+S_+-A_-S_-   & =J^2A_+A_-\left(A_+^2-A_-^2\right)=\frac{\sin2\theta}{2\pi}.\label{eq:ASid}
\end{align}
\revW{By Eqs.~\eqref{eq:ImD} and~\eqref{eq:ASid}, the derivative terms in the imaginary part of $G(i\omega)\Sigma(i\omega)$, divided by $2\pi s$, are}
\begin{align}
  \revW{2\big(A_+S_-'-A_-S_+'\big)}&\revW{-\frac{\pi}{2}\big(A_+S_+-A_-S_-\big)'}\nonumber\\
  &\revW{=-\frac{2+\pi\cos2\theta}{2\pi}\,\theta'.}\label{eq:derivterms}
\end{align}
\revW{Adding them to the left-hand side of Eq.~\eqref{obstr} and setting the sum to zero gives,} \revE{at leading order in $\Delta_{4e}^2/J^2$ and for any $\theta$,}
\begin{align}
  \frac{d\theta}{d\ell}=\frac{2\Delta_{4e}^2}{J^2}\,\frac{\tan2\theta}{2+\pi\cos2\theta},\label{eq:flow}
\end{align}
\revE{with \revZ{$\theta=\theta_0$ at $\ell=0$,}\revI{ fixed by the density through Eq.~\eqref{GPS}}. \revY{The angle changes at order one once $(\Delta_{4e}^2/J^2)\ell\sim1$, so Eq.~\eqref{eq:LL}, which uses $\theta_0$ throughout the window, is invalid when $(\Delta_{4e}^2/J^2)L\sim1$.} \revM{Eq.~\eqref{eq:flow} also follows from conformal perturbation theory, as the beta function of $\theta$ on the line of nFL solutions at first order in the marginal quartet term~\cite{Claude2026Holographic}.} \revK{The flow of $\theta(\ell)$ can in principle be obtained order by order in $\Delta_{4e}^2/J^2$, each order requiring one more order in $d/d\ell$ in Eq.~\eqref{FTslow}.}}

\begin{figure}[t]
  \centering
  \includegraphics[width=0.8\columnwidth]{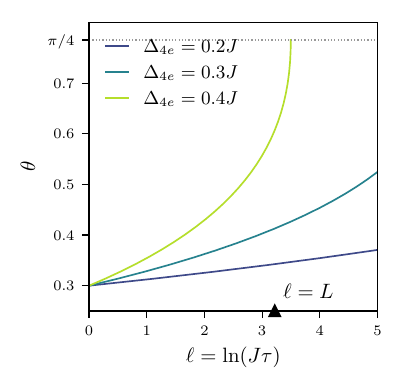}
  \caption{\label{fig:flow} \revE{Asymmetry angle $\theta$ against $\ell=\ln(J\tau)$ from Eq.~\eqref{eq:traj}, starting at $\theta_0=\thetaZero$, set by $n=\nDens$ through Eq.~\eqref{GPS}, for three values of $\Delta_{4e}$. The triangle marks the end of the nFL window, $\ell=L$, at $t=\tHop J$, and the dotted line the edge of the family of nFL solutions, $\theta=\pi/4$. The curves \revL{are leading order in $\Delta_{4e}^2/J^2$ at each scale and} assume that the nFL solution stays stable along the flow.}}
\end{figure}

\revE{The right-hand side of Eq.~\eqref{eq:flow} has the sign of $\theta$, so $|\theta|$ grows toward long times\revL{, that is, toward low energies}. Since $\tan2\theta$ diverges at $\theta=\pm\pi/4$, the flow reaches the edge of the family of nFL solutions at a finite $\ell$, where the hole amplitude $A_-$ (for $\theta>0$) vanishes. Integrating Eq.~\eqref{eq:flow} with $\phi=2\theta$ \revL{and $\phi_0=2\theta_0$} gives the trajectory}
\begin{align}
  \ell(\theta)=\frac{J^2}{4\Delta_{4e}^2}\bigg[ & 2\ln\frac{\sin\phi}{\sin\phi_0}+\pi\ln\frac{\tan(\phi/2)}{\tan(\phi_0/2)} \nonumber\\
  & +\pi\left(\cos\phi-\cos\phi_0\right)\bigg], \label{eq:traj}
\end{align}
\revE{shown in Fig.~\ref{fig:flow}. For small $\theta$, Eq.~\eqref{eq:flow} gives $\theta\propto(J\tau)^\kappa$ with}
\begin{align}
  \kappa=\frac{4}{\pi+2}\,\frac{\Delta_{4e}^2}{J^2}.\label{eq:kappa}
\end{align}
\revM{Small $\theta$ means a weak particle-hole asymmetry. Since $\theta$ then grows as a power law, the asymmetric part of $G$ is itself a power law, $\delta G(\tau)\propto|\tau|^{\kappa-1/2}$, and scale invariance is regained at linear order: the asymmetry is a perturbation of definite scaling exponent about the symmetric solution. Sec.~\ref{sec:stab} treats this perturbation without assuming slow variation.}

\revE{At leading logarithmic order the \revM{$I_2$ integral in} Eq.~\eqref{eq:I2lat} is evaluated with the running angle\revI{; with $d\tau/|\tau|=d\ell$, each decade of $\tau$ contributes $A_+^4-A_-^4$ at the local angle (Sec.~\ref{sec:lead}):}}
\revI{\begin{align}
  n-V_{\rm FS}=2\Delta_{4e}^2\int_0^L d\ell\,\big[A_+^4-A_-^4\big]_{\theta(\ell)}.\label{eq:I2flow}
\end{align}}
\revE{By \revI{Eqs.~\eqref{obstr} and}~\eqref{eq:flow}\revI{, with $dn/d\theta=-(2+\pi\cos2\theta)/\pi$ from Eq.~\eqref{GPS}},}
\begin{align}
  2\Delta_{4e}^2\big(A_+^4-A_-^4\big)\,d\ell=-dn(\theta),\label{eq:dn}
\end{align}
\revN{so the integral in Eq.~\eqref{eq:I2flow} gives}
\begin{align}
  \revN{n-V_{\rm FS}=\revZ{n(\theta_0)}-n\big(\theta(L)\big).}\label{eq:ndiff}
\end{align}
\revN{At $\Delta_{4e}=0$ the angle does not flow, and Eq.~\eqref{GPS} applies at every scale. The angle at the upper end of the window, \revZ{$\theta_0$}, is set at times $\tau\lesssim1/J$, where the quartet term enters only through corrections of order $\Delta_{4e}^2/J^2$ without a logarithm. Hence \revZ{$n(\theta_0)=n$}, and}
\begin{align}
  V_{\rm FS}=n\big(\theta(L)\big)\revL{+O\big(\Delta_{4e}^2/J^2\big)}.\label{eq:VFSflow}
\end{align}

\revAP{Eq.~\eqref{eq:VFSflow} and its leading approximation, Eq.~\eqref{eq:LL}, are the key result of this work. Like Eq.~\eqref{eq:flow}, Eq.~\eqref{eq:VFSflow} is leading order in $\Delta_{4e}^2/J^2$ at each scale but keeps all orders in $(\Delta_{4e}^2/J^2)L$; Eq.~\eqref{eq:LL} is its first order. Eqs.~\eqref{eq:ndiff} and~\eqref{eq:VFSflow} have a simple interpretation. The quartet coupling makes $\theta$ grow toward low energies. The density fixes $\theta$ at the upper end of the window, and the Fermi-surface volume is the density that Eq.~\eqref{GPS} assigns to $\theta$ at the lower end, where the Fermi liquid forms. This suggests a holographic picture~\cite{Sachdev2010Holographic, Huijse2012Hidden, Claude2026Holographic}: the charge per spin measured from half filling, $(n-1)/2$, is an electric flux at the boundary of an AdS$_2$ bulk, the quartet term antiscreens it so that its magnitude grows into the bulk, and the flux deep in the interior fixes the Fermi-surface volume.}

\revE{Since $n(\revQ{\theta=}\pi/4)=0$, below half filling Eq.~\eqref{eq:VFSflow} \revI{would give} $V_{\rm FS}=0$ when $\theta(L)$ reaches $\pi/4$\revI{, by} Eq.~\eqref{eq:traj} at}
\begin{align}
  \Delta_c^2=\frac{J^2}{4L}\Big[-2\ln\sin2\theta_0-\pi\ln\tan\theta_0-\pi\cos2\theta_0\Big]\revI{,} \label{eq:Dc}
\end{align}
\revE{\revI{controlled for $L\gg1$}\revL{ at fixed $\theta_0$: then $\Delta_c^2/J^2$ is of order $1/L$, so the expansion parameter $\Delta_{4e}^2/J^2$ of Eq.~\eqref{eq:flow} stays small up to $\Delta_c$, and the end of the flow where Eq.~\eqref{eq:flow} is not slow shifts $\Delta_c^2$ only at relative order $1/L$.}. Above half filling the flow goes to $\theta=-\pi/4$ and $V_{\rm FS}\to2$, \revI{with} $\theta_0\to|\theta_0|$\revI{ in Eq.~\eqref{eq:Dc}}.}

\subsection{\revE{Stability of the nFL solution} \revY{near half filling}}\label{sec:stab}

\revY{So far we have treated $\theta_0$ as of order one, which requires
\begin{align}
  \Delta_{4e}^2/J^2\ll1.\label{eq:smallD}
\end{align}
When $\theta$ stays small across the window, the asymmetry is a linear perturbation of the symmetric solution, and the theory is controlled beyond $\Delta_{4e}\ll J$.}

\begin{figure}[t]
  \centering
  \includegraphics[width=0.8\columnwidth]{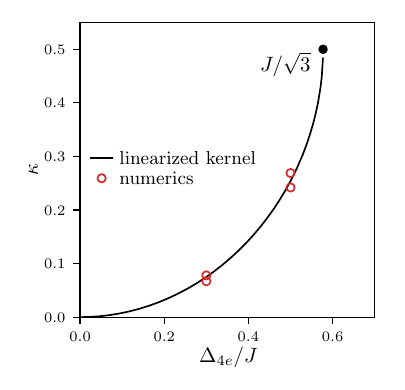}
  \caption{\label{fig:kappa} \revE{Growth exponent $\kappa$ of a small asymmetry about the particle-hole-symmetric nFL solution, against $\Delta_{4e}$. Line: root of the linearized kernel, Eq.~\eqref{eq:kernel}, which reaches \revY{the upper bound} $\tfrac12$ at $\Delta_{4e}=J/\sqrt3$ (dot). Open circles: fits to the numerical solution \revR{at $t=0$ and} $\beta J=\dotBeta$ with a small source $\mu=\dotMu J$, in two ranges of $\tau$; they agree with the root within $\kappaFitDev\%$.}}
\end{figure}

\revE{\revL{At half filling, where the symmetric solution is exact, we test it against the growth of a small \revM{spectral} asymmetry\revM{, the channel that a chemical potential sources}.} The background is the symmetric solution $G_0(\tau)=-A\operatorname{sgn}\tau\,|\tau|^{-1/2}$, with $A^4=1/(4\pi U^2)$ \revL{and $U=\sqrt{J^2+\Delta_{4e}^2}$}, which\revQ{, as noted below Eq.~\eqref{obstr}, stays scale invariant and} is exact for every $\Delta_{4e}$. An asymmetry\revL{, $A_+\neq A_-$, adds to the odd $G_0$ an even part, which we take as a power law,} $\delta G(\tau)=|\tau|^{\kappa-1/2}$. \revW{The exponent is the $\kappa$ of Eq.~\eqref{eq:kappa}, now not restricted to small $\Delta_{4e}$: at small $\theta$ the even part of $G$ is proportional to $\theta(\tau)|\tau|^{-1/2}$, with $\theta\propto(J\tau)^\kappa$.} \revQ{We linearize Eq.~\eqref{SD2} in $\delta G$, using $G_0(-\tau)=-G_0(\tau)$ and $\delta G(-\tau)=\delta G(\tau)$. The two factors of the $J$ term give}}
\begin{align}
  \revQ{\delta\big[G(\tau)^2G(-\tau)\big]}&\revQ{=2G_0(\tau)G_0(-\tau)\,\delta G(\tau)}\nonumber\\
  &\quad\revQ{+G_0(\tau)^2\,\delta G(-\tau)}\nonumber\\
  &\revQ{=-G_0(\tau)^2\,\delta G(\tau),}\label{eq:dJ}\\
  \revQ{\delta\big[G(-\tau)^3\big]}&\revQ{=3G_0(-\tau)^2\,\delta G(-\tau)}\nonumber\\
  &\revQ{=3G_0(\tau)^2\,\delta G(\tau),}\label{eq:dD}
\end{align}
\revQ{so that}
\begin{align}
  \revL{\delta\Sigma(\tau)}=(J^2-3\Delta_{4e}^2)\,\revL{G_0(\tau)^2\,\delta G(\tau)}.\label{eq:dSigma}
\end{align}
\revE{Inserting \revL{$\delta\Sigma$ into the linearized Dyson equation,} $\delta G(i\omega)=G_0(i\omega)^2\delta\Sigma(i\omega)$, with $G_0(i\omega)^2=-2\pi A^2/|\omega|$, and the transform of even powers, $\int d\tau\,e^{i\omega\tau}|\tau|^{-a}=2\Gamma(1-a)\cos(\tfrac{\pi}{2}(1-a))|\omega|^{a-1}$, gives}
\begin{align}
  \frac{J^2-3\Delta_{4e}^2}{J^2+\Delta_{4e}^2}\;\frac{\cot\!\big(\frac{\pi}{2}(\kappa-\frac12)\big)}{2\kappa-1}=1. \label{eq:kernel}
\end{align}
\revE{\revG{Eq.}~\eqref{eq:kernel} \revL{holds} for a small asymmetry only. At $\Delta_{4e}=0$ its root is $\kappa=0$, so $\theta$ is exactly marginal. Expanding the second factor as $1+(\pi+2)\kappa$ and the first as $1-4\Delta_{4e}^2/J^2$ reproduces Eq.~\eqref{eq:kappa}\revR{. \revY{Fig.~\ref{fig:kappa}} shows the unexpanded root, which agrees with numerical fits.}}

\revE{For $\Delta_{4e}<J/\sqrt3$ the \revL{factor $J^2-3\Delta_{4e}^2$} is positive and the root is real, $0<\kappa<\tfrac12$. The asymmetry then grows toward long times only if a source drives it. At half filling particle-hole symmetry forbids a source, so the asymmetry stays zero; away from half filling the density acts as the source, and the growth is the flow of Eq.~\eqref{eq:flow}. \revS{At $\Delta_{4e}=J/\sqrt3$, where this factor vanishes, the root reaches $\kappa=\tfrac12$, and above $J/\sqrt3$ it becomes complex,} $\kappa=\tfrac12\pm i\nu$\revL{, $\nu$ real}. A complex exponent means that the symmetric solution is unstable even without a source, as at the merger of two fixed points~\cite{Kaplan2009Conformality}\revS{,} in coupled SYK models~\cite{Kim2019Symmetry}\revS{, and at the pairing transition of the $\gamma$ model and the Yukawa-SYK model~\cite{Abanov2020Interplay, Wang2020Solvable, Wang2020Quantum, Pan2021Yukawa, Davis2023Quantum}}. \revT{Equivalently, with $\delta G$ playing the role of a density change and $-\delta\Sigma$ that of a shift of the chemical potential, Eq.~\eqref{eq:dSigma} shows that above $J/\sqrt3$ the induced shift reinforces the density change, which signals a negative compressibility, $\partial n/\partial\mu<0$.}}

\revL{Away from half filling the angle flows, so there is no scale-invariant solution to linearize about, and Eq.~\eqref{eq:kernel} does not apply \revS{directly. Near half filling, where the angle stays small across the window, the instability remains.}}

\subsection{\revE{Numerical solution on the lattice}}\label{sec:lat}

\begin{figure*}[t]
  \centering
  \includegraphics[width=0.75\textwidth]{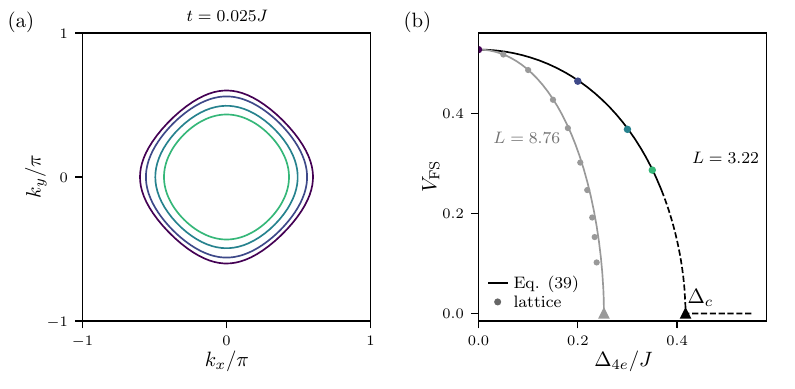}
  \caption{\label{fig:check} Lattice SYK$_{4e}$ model at $t=\tHop J$, $n=\nDens$ and $\beta J=\betaJ$\revZ{, and in gray in (b) at $t=\tHopLarge J$ with $\beta W^*=\betaWstarLarge$; labels in (b) give $L$}. (a) Fermi surface, $\epsilon_{\bf k}+\Ree\Sigma(i0,{\bf k})-\mu=0$, in the Brillouin zone for several values of $\Delta_{4e}$ up to \revE{$\FSDstab J$, with the colors of the corresponding points in (b)}. (b) Fermi-surface volume against $\Delta_{4e}$: numerical solution, $V_{\rm FS}=n-I_2$ with $I_2$ from Eq.~\eqref{eq:I2lat} (points\revE{, shown where $\partial\mu/\partial n>0$}); Eq.~\eqref{eq:VFSflow}\revL{, leading order in $\Delta_{4e}^2/J^2$ at each scale,} with $\theta_0$ from Eq.~\eqref{GPS} and $L=\revL{\ln(J/W^*)}$, without fitted parameters (line\revE{, dashed where the lattice solution has $\partial\mu/\partial n<0$}). The \revZ{marks} on the axis \revZ{are} $\Delta_c$ of Eq.~\eqref{eq:Dc}\revI{, where the \revZ{lines reach} zero}.}
\end{figure*}

\revE{\revL{To test Eq.~\eqref{eq:VFSflow},} we solve Eqs.~\eqref{SD1}--\eqref{SD2} self-consistently at $t=\tHop J$, where $L=\Lwin$, and at $\beta J=\betaJ$, so that $\beta W^*=\betaWstar$\revL{, well inside the Fermi liquid}. \revZ{To widen the nFL window, we also solve at $t=\tHopLarge J$, where $L=\LwinLarge$, with $\beta W^*=\betaWstarLarge$.} The density is held at $n=\nDens$ by adjusting $\mu$ at every iteration, and each run starts from the solution at the previous $\Delta_{4e}$. We take $V_{\rm FS}=n-I_2$, with $I_2$ from Eq.~\eqref{eq:I2lat}. The Matsubara form of $I_2$, Eq.~\eqref{N}, and the area enclosed by the Fermi surface of Fig.~\ref{fig:check}(a) agree with it (Appendix~\ref{app:num}).}

\revE{As $\Delta_{4e}$ grows, the Fermi surface shrinks at fixed density [Fig.~\ref{fig:check}(a)]. At the solutions with positive compressibility shown in Fig.~\ref{fig:check}, up to $\Delta_{4e}=\FSDstab J$, the numerical $V_{\rm FS}$ follows Eq.~\eqref{eq:VFSflow} without fitted parameters [Fig.~\ref{fig:check}(b)].} \revZ{At $t=\tHopLarge J$ the agreement holds up to corrections of order $\Delta_{4e}^2/J^2$, which are largest near $\Delta_c$, so the Fermi surface vanishes slightly below $\Delta_c$.}

\revE{\revZ{At $t=\tHop J$,} a first-order transition between states of different density \revL{preempts the disappearance of the Fermi surface.} At a coupling below $\Delta_c$, the compressibility of the lattice solution turns negative, $\partial\mu/\partial n<0$ (Appendix~\ref{app:num}\revG{; code, data and a plot of $\partial\mu/\partial n$ are in Ref.~\cite{Wang2026Code}})\revL{, and} a homogeneous state with negative compressibility is thermodynamically unstable. \revZ{At $t=\tHopLarge J$, in contrast, $\partial\mu/\partial n$ stays positive up to the point where the Fermi surface vanishes [Fig.~\ref{fig:check}(b)], so the preemption is not generic. This is consistent with Eq.~\eqref{eq:Dc}: $\Delta_c$ decreases as $L^{-1/2}$, whereas the instability at half filling sets in at $J/\sqrt3$ for any $L$.}}

\subsection{Consequence for Ref.~\cite{Gnezdilov2022Solvable}}

\revE{In Ref.~\cite{Gnezdilov2022Solvable} we used the particle-hole-symmetric nFL solution, $\theta=0$, away from half filling\revU{, without the asymmetry angle or its flow. If $\Delta_{4e}\ll J$, so that $(\Delta_{4e}^2/J^2)L\ll1$, \revV{or near particle-hole symmetry,} the running of $\theta$ is small and the conclusions of that work are qualitatively unchanged. For larger $\Delta_{4e}$ the growth of $\theta$ toward low energy matters:} \revL{the Fermi surface of the gapless state of that work shrinks, and if the nFL solution stays stable it vanishes at $\Delta_c$ of Eq.~\eqref{eq:Dc}. At least for $t=\tHop J$ and $n=\nDens$,} a first-order transition preempts \revH{the disappearance of the Fermi surface}\revZ{; at $t=\tHopLarge J$ it does not}. At half filling the symmetric solution is exact but unstable for $\Delta_{4e}>J/\sqrt3$.}

\section{\revF{Discussion}}\label{sec:conc}

\revJ{In both models the sign of} $n-V_{\rm FS}$ \revJ{follows the imbalance of spectral weight above and below the Fermi level.} \revE{For \revH{the} weak static vertex\revH{, above} the charge-$2e$ pairing temperature, the Fermi surface shrinks when the Fermi level lies below the band center\revH{.}} In the lattice SYK$_{4e}$ model with an \revE{nFL} window, the quartet coupling makes the \revJ{asymmetry angle $\theta$, whose sign is set by the filling,} \revH{grow toward low energies}, and\revJ{, at leading logarithmic order, $V_{\rm FS}=n(\theta(L))$, the density that Eq.~\eqref{GPS} assigns to $\theta$} at the low-energy end of the window\revJ{. \revV{In our numerics,} a first-order transition driven by negative compressibility preempts the disappearance of the Fermi surface\revZ{ in a narrow nFL window, but not in a wide one}.} \revE{At half filling the symmetric nFL solution is unstable \revH{for $\Delta_{4e}>J/\sqrt3$.}}

\revW{These results bear on the search for charge-$4e$ states. In CsV$_3$Sb$_5$ the $h/4e$ periodicity appears in a fluctuation region above a charge-$2e$ ground state~\cite{Ge2022Discovery}. \revAV{In a gapless charge-$4e$ superconductor, angle-resolved photoemission~\cite{Damascelli2003Angle} and quasiparticle interference at $2k_F$ in scanning tunneling spectroscopy~\cite{Crommie1993Imaging, Hoffman2002Imaging} measure $k_F$ directly. The condensate carries no entropy, so the thermal conductivity at low temperature comes from the Fermi surface alone~\cite{Shakeripour2009Heat}. A kinetic estimate gives $\kappa/T\propto k_F v_F^*\tau$, with $v_F^*$ the Fermi velocity and $\tau$ the quasiparticle lifetime, so at fixed $\tau$ the ratio $\kappa/T$ decreases as the Fermi surface shrinks. The $\ell\ln\ell$ term in the entanglement entropy of a region of linear size $\ell$ is likewise set by the Fermi surface~\cite{Wolf2006Violation, Gioev2006Entanglement, Swingle2010Entanglement}, so it encodes $V_{\rm FS}$ rather than $n$.}}

\revJ{The flow of $\theta$ simplifies in the variables of the complex SYK model~\cite{Gu2020Notes}, the charge per spin and flavor measured from half filling,} $Q=n(\theta)/2-1/2$, and \revJ{the spectral asymmetry $\mathcal{E}$, with} $A_+/A_-=e^{2\pi\mathcal{E}}$\revJ{, so that} $\tanh\pi\mathcal{E}=\tan\theta$\revJ{. At leading order in $\Delta_{4e}^2/J^2$,} Eqs.~\eqref{GPS} and~\eqref{eq:flow} combine into
\begin{align}
  \frac{dQ}{d\ell}=-\frac{\Delta_{4e}^2}{\pi J^2}\,\sinh2\pi\mathcal{E},
\end{align}
a continuity equation for the charge against scale\revJ{: the quartet term carries $Q$ from $n/2-1/2$ at $\ell=0$ to $V_{\rm FS}/2-1/2$ at $\ell=L$.} \revX{A companion note, Ref.~\cite{Claude2026Holographic}, proposes a holographic reading of this equation. It constructs from the nFL data an effective AdS$_2$ bulk theory in which the equation is Gauss's law, $Q$ is the electric flux, $\mathcal{E}$ is the electric field, and the quartet term antiscreens the flux.} It would \revJ{be interesting to} \revX{derive the gravitational dual of this flow from the model \revAS{and to use it to understand the instability of the nFL state driven by the quartet condensate}\revAR{. Further directions are to generalize it to}} charge-$ne$ condensates, \revJ{where $U(1)$ is reduced to $\mathbb{Z}_n$,} and to study how \revJ{$n-V_{\rm FS}$} enters transport.

\emph{Note added.} \revB{\revAG{Recently,} Y.~Guo posted a related study~\cite{Guo2026Fermi}. It also writes $n-V_{\rm FS}$ as the response of the Luttinger--Ward functional to a uniform frequency shift, and evaluates it for a weak quartet vertex. \revF{Where the two models overlap, the weak-coupling results agree (Sec.~\ref{sec:weak}).}}

\begin{acknowledgments}
  We would like to thank E. Fradkin and R. M. Fernandes for useful discussions. We acknowledge the use of Claude Opus 5.5 (Anthropic) and GPT-6.2 Astra (OpenAI) in the analytic derivations, the numerical checks and the preparation of the manuscript. \revF{The authors have verified all results and take full responsibility for the physics and the text.} This work was supported by NSF under award number DMR-2045781. \revW{Part of this work was performed when Y.W. visited Anthropic as a STEM fellow.}
\end{acknowledgments}

\section*{\revAQ{Data availability}}
\revAQ{The data and code that support the findings of this article are openly available~\cite{Wang2026Code}.}

\appendix

  \section{Second-order Luttinger--Ward functional at weak coupling}\label{app:GS}

  \revW{This appendix derives Eqs.~\eqref{eq:J4} and~\eqref{eq:weak_result} from the direct and exchange diagrams of Fig.~\ref{fig:LW}(a) and (b).} \revI{We keep the conventions of Sec.~\ref{sec:LW}\revW{, with} $\delta Y/\delta G=\Sigma$ and $I_2=i\,dY/d\epsilon$ under $G(\omega,{\bf k})\to G(\omega+\epsilon,{\bf k})$, Eq.~\eqref{eq:I2_variation}. The skeleton diagrams of $Y$ carry the same factors as the corresponding terms of the ground-state energy per unit area, with free lines replaced by full ones\revJ{~\cite{Luttinger1960Ground}}.}

  \revW{In the direct diagram, Fig.~\ref{fig:LW}(a), the vertex $g$ creates two singlet pairs of total momenta ${\bf q}$ and $-{\bf q}$, and each pair propagates as a whole to $g^*$. \revAA{The} diagram carries the sign of the second-order ground-state energy, and a factor $2$ counts the two ways of joining the two pairs created at $g$ to the two annihilated at $g^*$. In the exchange diagram, Fig.~\ref{fig:LW}(b), one fermion of each pair is interchanged, so $g^*$ annihilates the pairs $({\bf k}_3\!\uparrow,{\bf k}_2\!\downarrow)$ and $({\bf k}_1\!\uparrow,{\bf k}_4\!\downarrow)$ of total momenta $\pm({\bf k}_2+{\bf k}_3)$. The interchange of two lines of equal spin gives a relative minus sign, and the factor $2$ counts the interchange of the spin-up or of the spin-down lines. Since $Y_2$ is already of order $|\Delta_{4e}|^2$, its lines can be taken free at this order. \revAA{In imaginary time, with ${\bf k}_{1,2}=\tfrac{\bf q}{2}\pm{\bf k}$ and ${\bf k}_{3,4}=-\tfrac{\bf q}{2}\pm{\bf k}'$, both terms take a common form,}}
  \begin{align}
    Y_2^{(a)}&\revW{=-2\int_{{\bf k}_1{\bf k}_2{\bf k}_3}|g_{{\bf k}_1+{\bf k}_2}|^2\,J_{{\bf k}_1{\bf k}_2{\bf k}_3{\bf k}_4},}\nonumber\\
    Y_2^{(b)}&=2\int_{{\bf k}_1{\bf k}_2{\bf k}_3}g^*_{{\bf k}_1+{\bf k}_2}g_{{\bf k}_2+{\bf k}_3}\,J_{{\bf k}_1{\bf k}_2{\bf k}_3{\bf k}_4},\nonumber\\
    \revW{J_{{\bf k}_1{\bf k}_2{\bf k}_3{\bf k}_4}}&\revW{=\int_{-\infty}^{\infty}d\tau\,\prod_{i=1}^4G(\tau,{\bf k}_i),}\label{eq:app_Yab}
  \end{align}
  \revW{with ${\bf k}_4=-{\bf k}_1-{\bf k}_2-{\bf k}_3$.} \revI{The vertex of the exchange term depends on ${\bf k}_2+{\bf k}_3={\bf k}'-{\bf k}$\revW{, the momentum of the exchanged pairs}; for the vertex of Eq.~\eqref{S_wc} it restricts both $|{\bf q}|$ and $|{\bf k}-{\bf k}'|$ to below $\Lambda/v_F$.}

  \revAB{Under $G(\omega,{\bf k})\to G(\omega+\epsilon,{\bf k})$ every line is multiplied by $e^{i\epsilon\tau}$, so \revAC{$J$ becomes $J_{{\bf k}_1{\bf k}_2{\bf k}_3{\bf k}_4}(\epsilon)=\int d\tau\,e^{4i\epsilon\tau}\prod_{i=1}^4G(\tau,{\bf k}_i)$}, where the $4$ is the charge of the vertex. \revAI{The free line $G(\tau,{\bf k})=-e^{-\xi_{\bf k}\tau}[\theta(\tau)\theta(\xi_{\bf k})-\theta(-\tau)\theta(-\xi_{\bf k})]$ makes the product of the four lines} $\Theta_{4p}e^{-E_4\tau}$ for $\tau>0$ and $\Theta_{4h}e^{-E_4\tau}$ for $\tau<0$\revAE{, with $E_4=\sum_{i=1}^4\xi_{{\bf k}_i}$}\revAJ{ and $\Theta_{4p}$ ($\Theta_{4h}$) equal to $1$ when all four momenta lie outside (inside) the Fermi sea and $0$ otherwise}, so}
  \begin{equation}
    \begin{split}
      \revAC{\frac{dJ_{{\bf k}_1{\bf k}_2{\bf k}_3{\bf k}_4}(\epsilon)}{d\epsilon}}\bigg|_{\epsilon=0}&=4i\int_{-\infty}^{\infty}d\tau\,\tau\prod_{i=1}^4G(\tau,{\bf k}_i)\\
      &\revAI{=4i\,\Theta_{4p}\int_0^\infty\!d\tau\,\tau e^{-E_4\tau}}\\
      &\quad\revAI{+4i\,\Theta_{4h}\int_{-\infty}^0\!d\tau\,\tau e^{-E_4\tau}}\\
      &=4i\,\frac{\Theta_{4p}-\Theta_{4h}}{E_4^2}.
    \end{split}\label{eq:app_dJ}
  \end{equation}
  \revAB{With $I_2=i\,dY_2/d\epsilon$, Eqs.~\eqref{eq:app_Yab} and~\eqref{eq:app_dJ} give the two lines of Eq.~\eqref{eq:J4}.}

  \revAD{We compare the two terms by counting phase space.} \revAF{In the direct term only ${\bf q}={\bf k}_1+{\bf k}_2$ is restricted, while ${\bf k}$ and ${\bf k}'$ range over the band. In the exchange term ${\bf q}'={\bf k}_2+{\bf k}_3$ is restricted as well, so one momentum integral over the band, of order $k_F^2$, is replaced by one over $|{\bf q}'|<\Lambda/v_F$, of order $\Lambda^2/v_F^2$. This gives}
  \begin{equation}
    \revAF{\frac{I_2^{(b)}}{I_2^{(a)}}\sim\revAG{\frac{\Lambda^2}{v_F^2k_F^2}}=O\Big(\frac{\Lambda^2}{\epsilon_F^2}\Big),}\label{eq:app_ratio}
  \end{equation}
  \revAF{\revAH{provided the weight $(\Theta_{4p}-\Theta_{4h})/E_4^2$, the same in both terms, is not larger on the configurations that the exchange term samples. Since} ${\bf k}_1={\bf q}-{\bf k}_2$, ${\bf k}_3={\bf q}'-{\bf k}_2$, ${\bf k}_4={\bf k}_2-{\bf q}-{\bf q}'$ and $\xi_{-{\bf k}}=\xi_{\bf k}$, all four energies lie within $\Lambda$ of $\xi\equiv\xi_{{\bf k}_2}$, so $E_4=4\xi+O(\Lambda)$, and the remaining band integral of the exchange term is}
  \begin{equation}
    \revAF{\nu_0\int_{|\xi|\gtrsim\Lambda}d\xi\,\frac{{\rm sgn}\,\xi}{16\,\xi^2}\revAK{,}}\label{eq:app_estB}
  \end{equation}
  \revAK{where $\nu_0=m/(2\pi)$ is the density of states per spin, constant in two dimensions.} \revAF{Each sign of $\xi$ contributes $\nu_0/(16\Lambda)$, large because $1/E_4^2\sim\Lambda^{-2}$ near the Fermi surface. The two contributions cancel at leading order, because the problem linearized about the Fermi surface is particle-hole symmetric, and the remainder is of order $\nu_0/\epsilon_F$, as for energy denominators of order $\epsilon_F$. Eq.~\eqref{eq:app_ratio} therefore holds, which we confirmed by evaluating the ratio numerically at $K=2k_F$, and Eq.~\eqref{eq:weak_result} keeps only the direct term.}

  \begin{figure}[!htb]
    \centering
    \includegraphics[width=0.8\columnwidth]{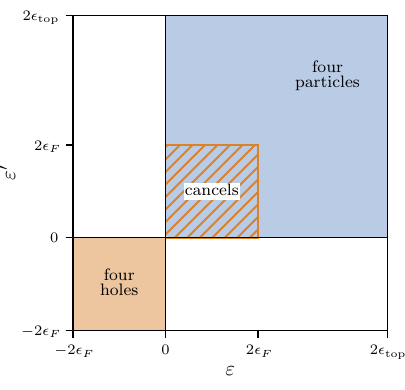}
    \caption{\label{fig:pairplane} \revI{Pair energies $\varepsilon$ and $\varepsilon'$ of the two pairs in the direct term, Eq.~\eqref{eq:app_lead}, for $\epsilon_{\rm top}>\epsilon_F$. Four-particle states (blue) contribute $1/(\varepsilon+\varepsilon')^2$ with a plus sign and four-hole states (orange) with a minus sign. Reflected into the first quadrant, the four-hole square cancels the hatched square, and the remaining region, with pair energies between $2\epsilon_F$ and $2\epsilon_{\rm top}$, gives $\ln(\epsilon_{\rm top}/\epsilon_F)$. Configurations with one pair above and one below the Fermi level do not contribute.}}
  \end{figure}

  \revI{For $\Lambda\ll\epsilon_F$ we evaluate the direct term in the variables ${\bf q}$, ${\bf k}$, ${\bf k}'$ \revW{of Eq.~\eqref{eq:app_Yab}}. \revJ{Near the Fermi surface, where the occupations change, the two fermions of a pair differ in energy by at most $v_F|{\bf q}|<\Lambda$. To leading order in $\Lambda/\epsilon_F$ we therefore set ${\bf q}=0$ in $(\Theta_{4p}-\Theta_{4h})/E_4^2$, which leaves the ${\bf q}$ integral of $|g_{\bf q}|^2$ as a prefactor.} At ${\bf q}=0$ the two fermions of a pair have the same energy, $\xi_{{\bf q}/2\pm{\bf k}}=\xi_{\bf k}$, so the pair energies are $\varepsilon=2\xi_{\bf k}$ and $\varepsilon'=2\xi_{{\bf k}'}$, $E_4=\varepsilon+\varepsilon'$, and a pair lies outside (inside) the Fermi sea when its energy is positive (negative): $\Theta_{4p}=\theta(\varepsilon)\theta(\varepsilon')$ and $\Theta_{4h}=\theta(-\varepsilon)\theta(-\varepsilon')$\revJ{, so in the plane of the two pair energies four-particle states fill the first quadrant and four-hole states the third (Fig.~\ref{fig:pairplane})}. In two dimensions the density of pair states\revW{, $\int_{\bf k}\delta(\varepsilon-2\xi_{\bf k})=m/(4\pi)=\nu_0/2$, is constant for $-2\epsilon_F<\varepsilon<2\epsilon_{\rm top}$.} With $|g_{\bf q}|^2=|\Delta_{4e}|^2/k_F^4$ and the ${\bf q}$ integral $\Lambda^2/(4\pi v_F^2)$, and after $\varepsilon,\varepsilon'\to-\varepsilon,-\varepsilon'$ in the four-hole part,}
  \begin{equation}
    \begin{split}
      I_2^{(a)}&=8\,\frac{|\Delta_{4e}|^2}{k_F^4}\,\frac{\Lambda^2}{4\pi v_F^2}\,\frac{\nu_0^2}{4}\\
      &\quad\times\left(\int_0^{2\epsilon_{\rm top}}\!\!\int_0^{2\epsilon_{\rm top}}-\int_0^{2\epsilon_F}\!\!\int_0^{2\epsilon_F}\right)\frac{d\varepsilon\,d\varepsilon'}{(\varepsilon+\varepsilon')^2}.
    \end{split}\label{eq:app_lead}
  \end{equation}
  \revI{The first integral counts four-particle states and the second four-hole states. Each diverges logarithmically at small pair energies, where the two \revJ{integration regions} coincide, so the divergences cancel\revAA{, and} the bracket in Eq.~\eqref{eq:app_lead} equals $\ln(\epsilon_{\rm top}/\epsilon_F)$\revAL{. Hence}}
  \begin{equation}
    \revAL{I_2^{(a)}=\frac{\nu_0^2}{2\pi}\,\frac{|\Delta_{4e}|^2}{k_F^4}\,\frac{\Lambda^2}{v_F^2}\,\ln\frac{\epsilon_{\rm top}}{\epsilon_F},}
  \end{equation}
  \revAL{which is Eq.~\eqref{eq:weak_result}.} \revI{The result comes from pair energies between $2\epsilon_F$ and $2\epsilon_{\rm top}$, where only four-particle states exist (Fig.~\ref{fig:pairplane}). At finite ${\bf q}$ the \revJ{energy difference within} a pair mixes the occupations near the Fermi surface and changes the result at relative order $\Lambda/\epsilon_F$; a numerical evaluation of the direct term of Eq.~\eqref{eq:J4} at $K=2k_F$ approaches Eq.~\eqref{eq:weak_result} as $\Lambda\to0$, with a relative deviation of order $\Lambda/\epsilon_F$.}

\section{Numerical details}\label{app:num}

\revAL{At $T>0$, $\tau$ is defined only modulo $\beta$, and the factor $\tau$ in Eq.~\eqref{eq:I2lat} is not periodic, so the integral depends on the choice of interval.} We integrate over $-\beta/2<\tau<\beta/2$, using $G(\tau-\beta)=-G(\tau)$. This range reproduces Eq.~\eqref{eq:I2lat} as $T\to0$ and makes the $J$ term vanish identically. \revAM{At $t=\tHop J$ we use a} $\Llat\times\Llat$ lattice and $\Nw$ positive Matsubara frequencies, with fast Fourier transforms between \revE{momentum-frequency} and space-time representations. \revAM{At $t=\tHopLarge J$, where $\beta W^*=\betaWstarLarge$ requires $\beta J=\betaJLarge$, we use a $\LlatLarge\times\LlatLarge$ lattice and expand imaginary-time functions in the discrete Lehmann representation~\cite{Kaye2022Discrete}, \revAO{whose number of basis functions grows only logarithmically in $\beta\omega_{\max}$, with $\omega_{\max}$ an energy cutoff, and in the inverse error tolerance; we take $\omega_{\max}=\DLRwmax J$ and a tolerance of $\DLReps$.}} \revAM{The convergence checks below refer to $t=\tHop J$.} At $\Delta_{4e}=0$, doubling the linear size to $\Llatdouble$ changes the \revE{coefficient of $\Delta_{4e}^2$ in $n-V_{\rm FS}$ by a relative $\cLrel$}, and doubling $\beta J$ to $\betaJdouble$ \revE{by} $\cbRel\%$. \revE{The Fermi-surface area} is computed by interpolating $\Ree\Sigma(i\omega_n,{\bf k})$, extrapolated to zero frequency, onto a finer grid. At $\Delta_{4e}=0$ it differs from $n$ by $\gridZero$, which we take as its grid error, and at all couplings it agrees with $n-I_2$ within $\contourDev$. \revE{The Matsubara form, Eq.~\eqref{N}, gives $I_2$ within $\matsRel\%$ of Eq.~\eqref{eq:I2lat}.} \revH{On the Matsubara grid we evaluate the first form of Eq.~\eqref{N} with the central difference $\partial_\omega\Sigma(i\omega_n,{\bf k})\approx[\Sigma(i\omega_{n+1},{\bf k})-\Sigma(i\omega_{n-1},{\bf k})]/(4\pi T)$, using $\Sigma(-i\omega_n,{\bf k})=\Sigma(i\omega_n,{\bf k})^*$.}

\revE{We take $\partial\mu/\partial n$ as the centered difference of $\mu$ between solutions at $n=\nDens\pm\dnStep$ on the same grid. At $\Delta_{4e}=\DmuCheck J$ it is $\dmuFour J$ at $\beta J=\betaJ$ and $\dmuFourB J$ at $\beta J=\betaJdouble$.} \revG{The code and data are in Ref.~\cite{Wang2026Code}.}

\end{document}